\documentclass[aps,prb,reprint,letterpaper,floatfix,superscriptaddress,nolongbibliography,showkeys,amsmath,amsfonts,amssymb]{revtex4-2}

\usepackage{CJK}
\usepackage[T1]{fontenc}
\usepackage{newtxtext,newtxmath}
\usepackage{graphicx}
\usepackage{xcolor}
\usepackage{amsmath}
\usepackage{amssymb}
\usepackage[colorlinks,linkcolor=blue,citecolor=blue,urlcolor=blue,hyperindex,pdfstartview=FitH,plainpages=false]{hyperref}
\usepackage[utf8]{inputenc}
\begin{document}

\title{Layer-Selective Dispersion Kinks and Constraints on Interband Scattering in Five-Layer Bi2245}
\author{Donghua Chen}
\thanks{These authors contributed equally to this work.}
\author{Jumin Shi}
\thanks{These authors contributed equally to this work.}
\affiliation{Beijing National Laboratory for Condensed Matter Physics, Institute of Physics, Chinese Academy of Sciences, Beijing 100190, China}
\affiliation{University of Chinese Academy of Sciences, Beijing 100049, China}
\author{Shichong Wang}
\affiliation{Key Laboratory of Artificial Structures and Quantum Control (Ministry of Education), School of Physics and Astronomy, Shanghai Jiao Tong University, Shanghai 200240, China}
\affiliation{Beijing National Laboratory for Condensed Matter Physics, Institute of Physics, Chinese Academy of Sciences, Beijing 100190, China}
\author{Shaofeng Duan}
\affiliation{Beijing National Laboratory for Condensed Matter Physics, Institute of Physics, Chinese Academy of Sciences, Beijing 100190, China}
\affiliation{Key Laboratory of Artificial Structures and Quantum Control (Ministry of Education), School of Physics and Astronomy, Shanghai Jiao Tong University, Shanghai 200240, China}
\author{Lingxiao Gu}
\author{Haoran Liu}
\author{Jiongyu Huang}
\author{Jianzhe Liu}
\author{Wenxuan Yang}
\affiliation{Beijing National Laboratory for Condensed Matter Physics, Institute of Physics, Chinese Academy of Sciences, Beijing 100190, China}
\affiliation{Key Laboratory of Artificial Structures and Quantum Control (Ministry of Education), School of Physics and Astronomy, Shanghai Jiao Tong University, Shanghai 200240, China}
\author{Dong Qian}
\affiliation{Key Laboratory of Artificial Structures and Quantum Control (Ministry of Education), School of Physics and Astronomy, Shanghai Jiao Tong University, Shanghai 200240, China}
\affiliation{Collaborative Innovation Center of Advanced Microstructures, Nanjing University, Nanjing 210093, China}
\affiliation{Tsung-Dao Lee Institute, Shanghai Jiao Tong University, Shanghai 200240, China}
\author{Lin Zhao}
\author{Wentao Zhang}
\email[Corresponding author: Wentao Zhang; ]{wentaozhang@iphy.ac.cn}
\author{Xingjiang Zhou}
\email[Corresponding author: Xingjiang Zhou; ]{xjzhou@iphy.ac.cn}
\affiliation{Beijing National Laboratory for Condensed Matter Physics, Institute of Physics, Chinese Academy of Sciences, Beijing 100190, China}

\date {\today}
\begin{abstract}
Multilayer cuprates host bands derived from inequivalent CuO$_2$ planes with distinct low-temperature gap scales and local lattice environments. Using high-resolution laser angle-resolved photoemission spectroscopy on a local region assigned to five-layer $\mathrm{Bi_2Sr_2Ca_4Cu_5O_{14+\delta}}$, we resolve dispersion kinks near 70 and 100 meV in bands assigned to the outer (OP) and innermost (IP0) CuO$_2$ planes, respectively. We also observe a finite off-nodal gap on the IP0 pocket at a hole concentration of $p\simeq0.048$, close to $5\%$.
Across the measured momentum range, the corresponding characteristic energies extracted from the real part of the self-energy ($\mathrm{Re}\Sigma$) remain nearly constant, with no resolved secondary anomaly at the other band's characteristic scale. The kink energies are consistent with coupling to oxygen modes when the final-state gaps are included.
A phenomenological two-band electron--phonon calculation with fixed $d$-wave gaps shows that OP--IP0 scattering can produce additional self-energy peaks or shoulders. The absence of resolved secondary features constrains the corresponding mode-resolved OP--IP0 scattering channels within the model and experimental resolution.
\end{abstract}
\keywords{Multilayer cuprates; ARPES; dispersion kinks; electron-phonon coupling; interband scattering}
\maketitle

\begin{figure*}
\centering\includegraphics[width = 2\columnwidth] {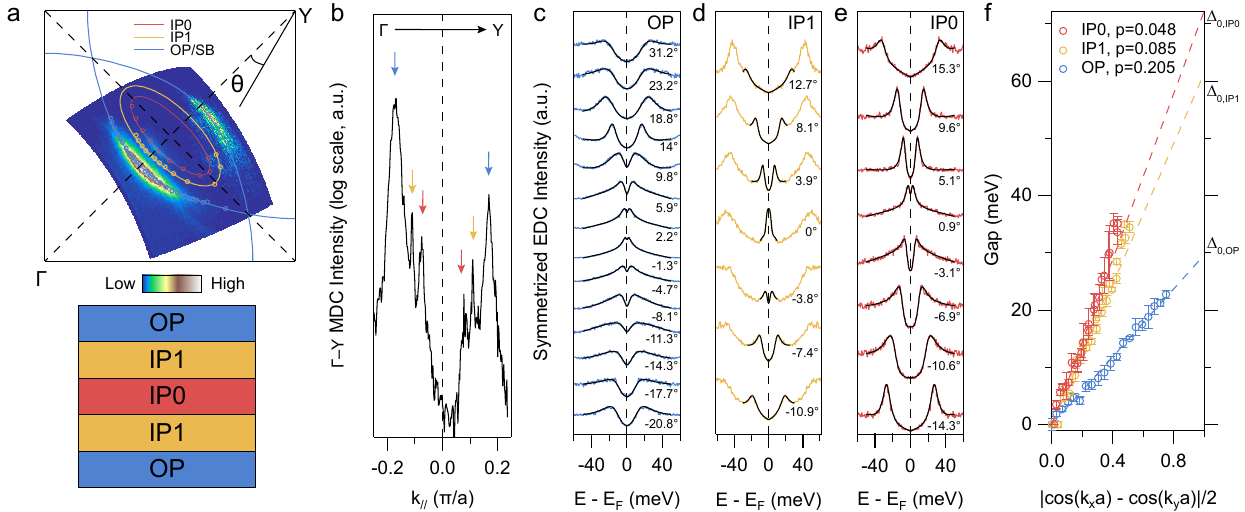}
	\caption{
		Layer-resolved Fermi surfaces and low-temperature gaps in a region assigned to five-layer Bi2245. 
		(a) Fermi-surface mapping measured below 4 K (upper panel) and the assigned five-layer stacking sequence (bottom panel). IP1 labels the inner planes adjacent to IP0; SB denotes the shadow band. 
		(b) $\mathrm{\Gamma}$--Y momentum distribution curve (MDC). 
		(c–e) Symmetrized energy distribution curves (EDCs) measured at different momenta along the OP, IP1, and IP0 Fermi surfaces, respectively. The black curves are fits to the symmetrized EDCs using a phenomenological spectral function, from which the gap magnitudes were extracted. The Fermi momenta are parameterized by the angle $\theta$.
		(f) Low-temperature gaps along the OP, IP1, and IP0 Fermi surfaces plotted as a function of the $d$-wave form factor $|\cos(k_xa)-\cos(k_ya)|/2$. Dashed lines are linear extrapolations. 
	}
	\label{Fig1}
\end{figure*}

\section{Introduction}

The low-energy electronic structure of cuprate superconductors is shaped by strong correlations and by coupling to collective excitations, including lattice and spin degrees of freedom \cite{Damascelli2003ARPES,Sobota2021QM,Lanzara2001ph50to80,Kordyuk2006NodalSpectrum}. Angle-resolved photoemission spectroscopy (ARPES) detects such interactions through anomalies in the quasiparticle self-energy, commonly observed as changes in dispersion velocity and scattering rate \cite{Zhou2018ARPES,Borisenko2006kink}. Two recurrent renormalization scales near 70 and 40 meV have been reported over broad momentum, doping, and temperature ranges in several cuprate families \cite{Lanzara2001ph50to80,Bogdanov2000ph50,Zhou2003UniversalNodal,Zhang2008Nodal,Sato2003AN,Gromko2003AN,Kim2003AN,Cuk2004ANandNormal,Meevasana2006Doping,Lee2008SuperconductivityInduced,Anzai2017NewLandscape,Yan2023coexisting}. In-plane Cu--O bond-stretching or breathing modes and out-of-plane oxygen modes, including apical-oxygen-related vibrations, are plausible contributors at these energies. The mode assignment remains uncertain, and electronic collective modes may also contribute \cite{Johnston2010oxygenPhonon}.

An apparent kink energy in the superconducting state should not be equated directly with a bare boson energy. For coupling that samples an extended portion of a $d$-wave Fermi surface including its nodes, the boson-emission contribution to $-\mathrm{Im}\Sigma$ has a threshold at the mode energy in the zero-temperature, sharp-mode limit. Scattering into gapped regions can produce a prominent self-energy structure near the mode energy plus a large final-state gap \cite{Sandvik2004Simulation,Yan2023coexisting}. The resulting feature depends on the gap distribution, the momentum structure of the coupling vertex, and the available final states. This complication is especially relevant in multilayer cuprates, where bands derived from inequivalent CuO$_2$ planes have different carrier densities, gap scales, and local lattice environments.

Layer-dependent dispersions and kink energies have previously been resolved in four- and three-layer cuprates \cite{Chen2009LayerDependentCoupling,Ideta2013TrilayerEPC,Chen2025Bi2223NodalDynamics}. Other work has established both sharply resolved inner-plane states in five- and six-layer compounds \cite{Kunisada2020BCCOF5L,Kurokawa2023BCCOF6L} and coherent Bogoliubov-quasiparticle hybridization between adjacent planes in Bi2223 \cite{Ideta2021BogoliubovHybridization}. We therefore distinguish constraints on individual interband scattering channels from conclusions about the overall interlayer coupling. Spatially resolved ARPES has further shown that Bi2223 host crystals can contain local $\mathrm{Bi_2Sr_2Ca_{n-1}Cu_nO_{2n+4+\delta}}$ intergrowth regions with $n=3$--8 \cite{LIANG2002Growth,Zechao2023Multi,Chen2026PersistentFermiPockets,Luo2026Coexistence}. These intergrowths allow regions with different layer numbers to be studied within the same host crystal.

Here we use high-resolution laser ARPES to study a local region assigned to five-layer Bi2245. The enlarged IP0 Fermi pocket corresponds to a hole concentration of $p\simeq0.048$, close to $5\%$, and exhibits a finite gap away from the node, in contrast to the gapless IP0 pockets previously reported at lower doping in five-layer Bi2245 \cite{Chen2026PersistentFermiPockets}. We resolve an OP kink near 70 meV and an IP0 kink near 100 meV with both nearly independent of momentum over the measured range. No secondary anomaly at the other band's characteristic energy is resolved. We compare these observations with a two-band electron--phonon model using gaps constrained by experiment. The calculation tests whether interband OP--IP0 scattering would produce secondary self-energy features that are absent from the measured spectra.

\section{Energy gap and layer assignment}

Layer-resolved electronic-structure measurements were performed using a high-resolution laser ARPES system equipped with a 7-eV laser source  \cite{Huang2022HighResolutionTRARPES,Duan2022SamplePositionAutocorrection}. 
The repetition rate of the laser was set to 1 GHz to reduce space-charge effects.
The overall experimental energy resolution was better than 1 meV.
The probe spot was smaller than 35 $\mu$m, enabling measurements of spatially localized intergrowth regions \cite{Wang2026interband}. 
The bulk Bi2223 host crystal, which contains spatially localized higher-layer intergrowths, was cleaved in situ and measured below 4 K at a base pressure below $3\times10^{-11}$ mbar. The Fermi level $E_F$ was calibrated by fitting the Fermi cutoff of Bi$_2$Se$_3$ measured under the same conditions. All quantitative kink analyses reported below use these low-temperature data.

Figure~\ref{Fig1} summarizes the Fermi-surface geometry and low-temperature gap structures in the measured multilayer region. 
Three Fermi-surface sheets are resolved in the measured region [Fig.~\hyperref[Fig1]{\ref{Fig1}(a)}]. Based on their relative areas, the expected layer-dependent hole-density hierarchy, and comparison with established five- and six-layer Fermi-surface geometries, we assign these sheets to OP, IP1, and IP0 \cite{Kunisada2020BCCOF5L,Kurokawa2023BCCOF6L,Chen2026PersistentFermiPockets}. 
The Fermi-surface areas give estimated hole concentrations of $p_{\mathrm{IP0}}\simeq0.048$, $p_{\mathrm{IP1}}\simeq0.085$, and $p_{\mathrm{OP}}\simeq0.205$ holes per Cu. The increase in hole concentration from IP0 to OP is consistent with the layer assignments.
The relative $\Gamma$--Y crossing separations [Fig.~\hyperref[Fig1]{\ref{Fig1}(b)}] and the size of the smallest pocket more closely resemble the reported five-layer geometry than its six-layer counterpart. 
We therefore refer to this local intergrowth region as Bi2245, with the stacking sequence OP--IP1--IP0--IP1--OP.

The low-energy electronic structure also distinguishes the inner and outer sheets. 
For both IP0 and IP1, spectral weight extends across the antiferromagnetic Brillouin-zone boundary (AFZB) and connects to the corresponding sheets, consistent with pocket-like contours rather than isolated one-sided arcs.
By contrast, the intersection between the OP Fermi surface and the AFZB is located much closer to the antinodal region.
We therefore treat IP0 and IP1 as inner-plane Fermi pockets. OP is described phenomenologically as a conventional outer-plane Fermi surface, and the additional feature near the AFZB is assigned to the crossing between the main band and its $\mathrm{(\pi,\pi)}$-shifted shadow counterpart \cite{Nakayama2006shadowbandBi2201,Mans2006shadowbandBi2212}.

At temperatures below 4 K, the symmetrized EDCs show gap-like peak structures on all three assigned Fermi-surface sheets [Fig.~\hyperref[Fig1]{\ref{Fig1}(c-e)}]. Fits using the phenomenological spectral function of Norman et al.~\cite{Norman1998SpectralFunction} yield gap magnitudes that increase away from the nodal direction. Over the measured momentum ranges, the gaps approximately follow the $d$-wave form factor $|\cos(k_xa)-\cos(k_ya)|/2$ [Fig.~\hyperref[Fig1]{\ref{Fig1}(f)}]. Linear fits extrapolated to a form factor of unity give effective amplitudes $\Delta_0^{\mathrm{fit}}=30$, 60, and 72 meV for OP, IP1, and IP0, respectively. These extrapolated values should be distinguished from the largest gaps measured directly on the accessible parts of the three sheets, approximately 22, 35, and 35 meV, respectively.

For OP, the EDC peaks broaden toward the antinodal region, so the largest reliably extracted gap is about 22 meV; the 30-meV extrapolated amplitude is used as the maximum on the full model OP Fermi surface. The IP0 pocket does not reach the antinode. Its 72-meV extrapolated amplitude parameterizes the gap variation on the pocket. The maximum gap on the model pocket is constrained to 35 meV; the 72-meV amplitude does not represent a gap reached on that pocket (Appendix~\ref{App:two_band} and Table~\ref{tab:global_parameters}).

Notably, the IP0 hole concentration reaches $p\simeq0.048$, close to $5\%$. To our knowledge, this is the first ARPES observation of an IP0 Fermi pocket at such a high hole concentration in five-layer Bi2245, together with a clearly resolved gap away from the node. It extends the previously accessed IP0 doping range: earlier measurements of five-layer Bi2245 at 15 K found gapless IP0 pockets at lower hole concentrations, including $p\simeq0.037$ \cite{Chen2026PersistentFermiPockets}.
In seven-layer Bi2267, measurements at 20 K yield a maximum gap of approximately 42 meV and an extrapolated $d$-wave amplitude of approximately 76 meV for the IP1 pocket at $p\simeq0.055$ \cite{Luo2026Coexistence}, compared with approximately 35 and 72 meV, respectively, for the present IP0 pocket. The similar extrapolated amplitudes suggest comparable low-temperature gap scales near $5\%$ doping despite the different layer number and plane position.

\section{Layer-resolved dispersion kinks}\label{Sec:layer_kinks}

\begin{figure}[tbp]
	\includegraphics[width = 1\columnwidth] {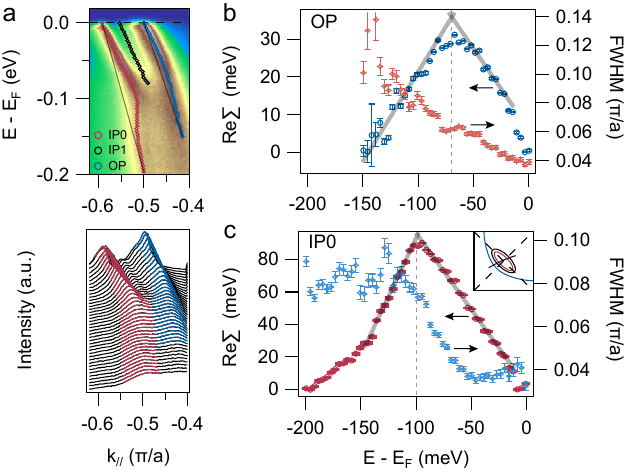}
	\caption{
		Comparison of near-nodal dispersion renormalization between OP and IP0. 
		(a) Top panel: ARPES intensity and MDC-derived dispersions for a representative near-nodal cut. Gray lines denote the bare-band references used for self-energy extraction. Bottom panel: MDCs extracted from the top panel. Red and blue curves are Lorentzian fits to the MDCs of the IP0 and OP bands, respectively.
		(b, c) Real parts of the self-energy, $\mathrm{Re}\Sigma$, and MDC linewidths for the OP and IP0 bands.
		Error bars reflect uncertainties propagated from the MDC fits.
	}
	\label{Fig2}
\end{figure}

Figure~\hyperref[Fig2]{\ref{Fig2}(a)} shows kinks near 70 meV in OP and 100 meV in IP0. The two bands remain spectrally separated throughout the measured energy window.
Band overlap is therefore unlikely to account for the two kink energies.
Sharp, long-lived quasiparticles have also been reported on small, lightly doped Fermi pockets of the structurally protected inner CuO$_2$ planes in multilayer cuprates \cite{Kunisada2020BCCOF5L,Kurokawa2023BCCOF6L}.
The IP0 quasiparticle peaks are narrower than those of OP.
The peak in $\mathrm{Re}\Sigma$ is accompanied by a change in the MDC linewidth at a comparable energy [Fig.~\hyperref[Fig2]{\ref{Fig2}(b,c)}], supporting a common self-energy origin for the velocity and linewidth anomalies.

\begin{figure}[tbp]
	\centering\includegraphics[width = 1\columnwidth] {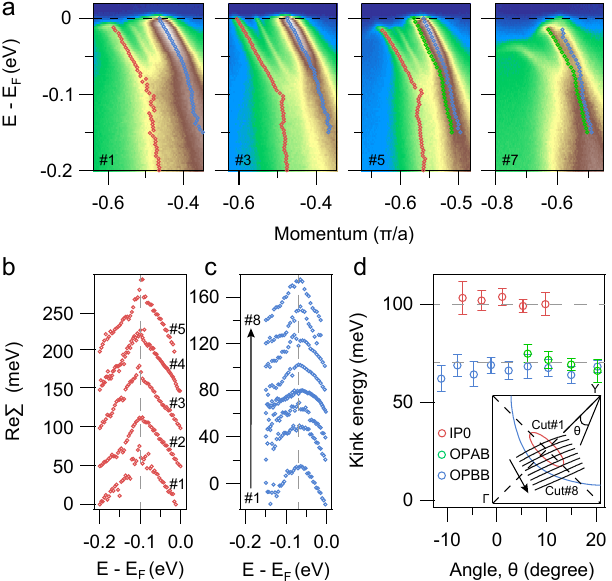}
	\caption{
		Momentum dependence of the OP and IP0 kink energy scales. 
		(a) ARPES intensity maps and quasiparticle dispersions along a series of momentum cuts. 
		(b--c) Corresponding $\mathrm{Re}\Sigma$ for IP0 and the two resolved OP branches (labeled OPAB and OPBB), vertically offset for clarity. 
		(d) Kink energies determined from the intersections of piecewise-linear fits to $\mathrm{Re}\Sigma$, shown as a function of the Fermi-surface angle $\theta$. The inset shows the measured momentum cuts. Gray dashed lines are guides to the eye for comparing the $\mathrm{Re}\Sigma$ characteristic energies. 
	}
	\label{Fig3}
\end{figure}

To extract the self-energy for all measured momentum cuts, we use phenomenological linear bare-band references connecting the Fermi crossings to MDC-derived dispersion points at approximately $-150$~meV (OP) and $-200$~meV (IP0), following Lee et al.~\cite{Lee2008SuperconductivityInduced}. The kink energies plotted in Fig.~\hyperref[Fig3]{\ref{Fig3}(d)} are determined from the intersections of piecewise-linear fits to $\mathrm{Re}\Sigma$. We use the same criterion to test steeper and flatter linear references for the representative cut in Fig.~\ref{Fig2}. Although the self-energy amplitudes and line shapes change, the extracted characteristic energies remain almost the same.

Resonant inelastic x-ray scattering measurements on electron-doped infinite-layer Sr$_{0.9}$La$_{0.1}$CuO$_2$ revealed a peak near 95 meV that was assigned to a high-energy phonon \cite{Hepting2022GappedCollective}. A similar assignment appears less likely for hole-doped five-layer Bi2245, which differs substantially in crystal structure and electronic environment. Moreover, a mode near 100 meV would need sufficiently band-selective coupling to account for the anomaly in IP0 and the absence of a resolved counterpart in OP. Such an assignment would also require a coupling strength sufficient to reproduce the observed kink.

The IP0 anomaly near 100 meV is compatible, within uncertainty, with a contribution from an approximately 70-meV in-plane-oxygen mode combined with the largest gap sampled on the IP0 Fermi-surface sheet. Likewise, the OP anomaly near 70 meV is compatible with a lower-energy mode near 40 meV combined with an OP gap scale of approximately 30 meV, as estimated from the $d$-wave extrapolation; such a mode may involve out-of-plane or apical-oxygen-related motion \cite{Johnston2010oxygenPhonon,Sandvik2004Simulation}.
An earlier Bi2223 study observed comparable layer-dependent kink scales but discussed a different decomposition of the IP self-energy \cite{Ideta2013TrilayerEPC}.

We next examine the momentum dependence of the two kink energies.
Fig.~\hyperref[Fig3]{\ref{Fig3}(a)} shows the ARPES intensity maps for a series of momentum cuts, with the MDC-derived quasiparticle dispersions overlaid. Away from the nodal direction, the OP spectral weight resolves into two nearby branches without a resolvable difference in their low-temperature gaps. 
The corresponding real parts of the electron self-energy, $\mathrm{Re}\Sigma$, are shown in Fig.~\hyperref[Fig3]{\ref{Fig3}(b,c)}. 
Within the uncertainties, the kink energies remain near 70 meV in OP and 100 meV in IP0 over the measured cuts [Fig.~\hyperref[Fig3]{\ref{Fig3}(d)}]. No secondary peak is resolved at the other band's characteristic energy.

\section{Phenomenological two-band calculation}
\label{Sec:two_band}

We extend the single-band electron--phonon model of Sandvik et al.~\cite{Sandvik2004Simulation} to OP and IP0. The calculation uses a Fermi-surface projection of the normal Migdal--Eliashberg equation \cite{Migdal1958ElectronLattice,Eliashberg1960} with fixed gap inputs and is not self-consistent. The two nearby OP branches are represented by one band, and IP1 is omitted. Possible contributions involving IP1 are discussed in Appendix~\ref{App:two_band}. The calculation is intended as a qualitative comparison of scattering channels.

The fixed-gap approximation allows scattering channels to be compared on the same prescribed superconducting background. It does not test how self-consistent gap feedback would change the calculated feature positions and strengths, or whether electron--phonon coupling generates the observed superconducting state. The measured kink energies are independent of this approximation, whereas the predicted secondary features and the resulting channel-specific constraints depend on the input gap distributions and model parameters.

\begin{figure}
	\includegraphics[width = 1\columnwidth] {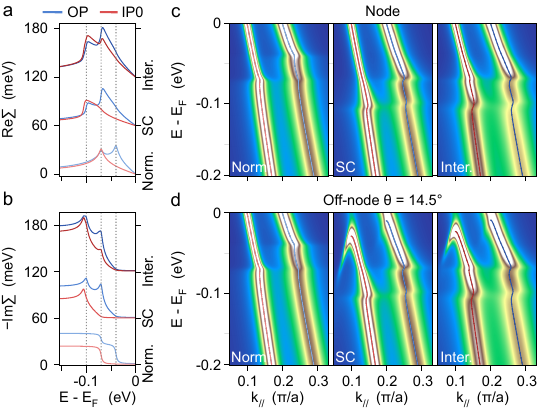}
	\caption{
		Two-band electron--phonon calculations with prescribed gaps. Red and blue denote IP0 and OP, respectively. Real part (a) and negative imaginary part (b), $-\mathrm{Im}\Sigma_N^R$, of the normal self-energy. Curves with vertical offsets of 0, 60, and 120 meV show, from bottom to top, the ungapped reference (``Norm.''), the superconducting calculation with intraband coupling only (``SC''), and that including OP--IP0 scattering (``Inter.''). Normal electron--phonon coupling is retained in all three cases. (c,d) Nodal and off-nodal spectral functions, respectively; the same three calculations are arranged from left to right. The off-nodal angle $\theta=14.5^\circ$ in (d) follows the experimental angle convention defined in Fig.~\ref{Fig1}. Dashed guides mark characteristic energies discussed in the text. Model parameters and conventions are specified in Sec.~\ref{Sec:two_band} and Appendix~\ref{App:two_band}.
	}
	\label{Fig4}
\end{figure}

We use representative Einstein modes at $\Omega_1=40$ meV and $\Omega_2=70$ meV, with fixed input gap maxima $\Delta_{\mathrm{OP}}^{\max}=30$ meV and $\Delta_{\mathrm{IP0}}^{\max}=35$ meV. The 30-meV OP value is constrained by the extrapolated $d$-wave amplitude and represents the assumed maximum over the full model OP Fermi surface. The final-state average can include OP regions outside the momentum range directly accessed in the present experiment. Figure~\ref{Fig4} compares an ungapped reference, a superconducting calculation with intraband coupling only, and one additionally including OP--IP0 electron--phonon scattering. Normal electron--phonon coupling is retained in all three cases; the ungapped reference is not a finite-temperature prediction. Within this illustrative model, the 40-meV contribution is assigned to apical-oxygen vibrations associated with the outer CuO$_2$ planes. The layer dependence is represented by effective coupling parameters, with both directions of OP--IP0 scattering retained for each mode in the interband calculation (Table~\ref{tab:epc_parameters}), as discussed in Appendix~\ref{App:two_band}.

For a broad angular average over a $d$-wave Fermi surface, nodal states allow a continuum starting at $\Omega_\nu$, while larger final-state gaps can generate prominent structures near $\Omega_\nu+\Delta_b^{\max}$. For the chosen parameters, the OP calculation gives a dominant anomaly near 70 meV with a weaker higher-energy shoulder, while IP0 exhibits a higher-energy anomaly [Fig.~\ref{Fig4}(a,b)]. The apparent kink energies vary only weakly between nodal and off-nodal spectra [Fig.~\ref{Fig4}(c,d)], despite their different local gaps. In this approximation, the initial-state momentum dependence has been averaged out, and each band is described by the same $\Sigma_a(\omega)$ for all cuts.

For a fixed mode energy and coupling vertex, changes in the effective final-state gap should generally shift the kink energy, schematically $E_{\mathrm{kink}}(p)\sim\Omega+\Delta_{\mathrm{eff}}(p)$. Thus, if the IP0 kink remains near 100 meV as doping changes the gap substantially, the simple assignment to a 70-meV mode plus the IP0 gap cannot by itself account for that behavior. Such weak doping dependence would require, for example, a redistribution of the final-state weights that keeps the sampled gap scale nearly unchanged, compensating changes in the mode spectrum, or a mechanism beyond the present fixed-parameter model. The same issue applies to the 70-meV OP feature if it is assigned to a 40-meV mode plus a doping-dependent gap. The present data establish weak momentum dependence at the measured doping; the doping dependence remains to be measured.

The present measurements do not exclude high-energy phonons, as discussed in Sec.~\ref{Sec:layer_kinks}, or magnetic excitations.
Discriminating these possibilities requires layer-resolved excitation spectra and coupling strengths that are not established here. Differences in local oxygen coordination may affect the coupling strengths. However, the absence of local apical oxygen on IP0 does not by itself rule out coupling of IP0 electrons to phonon modes involving apical-oxygen motion. The strength of such coupling depends on the relevant electron--phonon matrix elements (Appendix~\ref{App:two_band}). Any explanation must account for the band selectivity and weak momentum dependence of the kinks, including the effects of final-state gaps.

For the parameters used in Fig.~\ref{Fig4}, scattering into IP0 final states through the 70-meV mode can produce an OP self-energy feature near $70+35=105$ meV, while scattering into OP final states through the 40-meV mode can produce an IP0 feature near $40+30=70$ meV. Other contributions may overlap existing anomalies. Weaker interband coupling reduces the additional self-energy contributions; phonon broadening smooths these structures, while electronic linewidths and experimental resolution further affect their visibility in the spectra. The absence of resolved secondary features therefore provides a qualitative constraint on distinguishable mode-resolved channels for the assumed parameters, rather than a fitted quantitative upper bound on interband coupling or a measure of the overall interlayer coupling strength.

\section{Conclusion}

In summary, laser ARPES resolves distinct kink energies near 70 and 100 meV in bands assigned to the OP and IP0 planes of a five-layer Bi2245 region. At temperatures below 4 K, we also observe a finite off-nodal gap on the IP0 Fermi pocket with an estimated hole concentration of $p\simeq0.048$, close to $5\%$. The two scales remain nearly momentum independent over the measured cuts and are accompanied by band-selective structures in $\mathrm{Re}\Sigma$ and the MDC linewidth. The observed energies are consistent with the mode-plus-gap interpretation, although this agreement does not uniquely identify the underlying bosonic mechanism. The phenomenological two-band electron--phonon calculation with prescribed gaps shows how selected OP--IP0 scattering channels can generate distinguishable secondary features. The absence of resolved secondary features constrains these mode-resolved contributions within the model and experimental resolution. 
In situ doping and high-precision temperature-dependent ARPES, combined with independent measurements of each plane's hole concentration, could track the gaps and kink energies on each Fermi-surface sheet. These measurements would test whether the kink energies follow changes in the final-state gaps.

\section*{Availability of data and materials}
The data that support the plots within this paper and other findings of this study are available from the corresponding author upon reasonable request.

\section*{Declarations}
Ethics approval and consent to participate
This study does not involve ethical issues.

\section*{Competing interests}
The authors declare no competing interests.

\section*{Author contributions}
XZ and WZ proposed and designed the research. DC, SW, SD, LG, HL, JH, JL, WY, DQ, and WZ contributed to the development and maintenance of the ARPES system. DC collected the ARPES data in cooperation with JS. JS, LZ and XZ prepared the single-crystal sample. DC and WZ performed the phenomenological simulation. DC drafted the manuscript under the supervision of WZ and XZ, and all authors read and approved the final manuscript. 

\section*{Acknowledgments}
W. T. Z. acknowledges support from the National Key R\&D Program of China (Grants No. 2021YFA1401800 and No. 2021YFA1400202) and National Natural Science Foundation of China (Grant No. 12525404). S. F. D. acknowledges support from the National Natural Science Foundation of China (Grant No. 12304178). This work was supported by the CAS Superconducting Research Project under Grant No. [SCZX-0101].

\appendix
\section{Details of the two-band electron--phonon simulation}
\label{App:two_band}

We extend the self-energy calculation of Sandvik~\textit{et al.}~\cite{Sandvik2004Simulation} to the OP and IP0 bands.
For the simulations in Fig.~\ref{Fig4}, the layer-dependent gaps are fixed inputs constrained by the measured gaps and their $d$-wave extrapolations. They are not obtained from the electron--phonon interaction. We evaluate only the normal electron--phonon self-energy on this prescribed BCS background, without solving the anomalous Eliashberg equation or updating the gaps self-consistently.
To specify this approximation, we denote by $\lambda_{\phi,ab}^{\nu}$ the effective dimensionless electron--phonon coupling in the anomalous (pairing) channel, and by $\delta\Phi_a^{\mathrm{ph}}(\omega)$ the corresponding phonon-induced correction to the anomalous self-energy of band $a$. Here $a,b\in\{\mathrm{OP},\mathrm{IP0}\}$ label the band whose self-energy is evaluated and the final-state band, respectively; $\nu$ labels the phonon mode, and $\omega=E-E_F$ is the energy relative to the Fermi level. For the present calculation, we set
\begin{equation}
\lambda_{\phi,ab}^{\nu}=0,\qquad
\delta\Phi_a^{\mathrm{ph}}(\omega)=0
\label{eq:no_anomalous_epc}
\end{equation}
for every band pair and phonon mode. This removes the phonon-induced anomalous correction while retaining the experimentally prescribed finite gap in the superconducting calculations. The same gap inputs are used in the intraband-only and interband-scattering cases. 
IP1 is omitted, and interlayer effects are represented only by interband scattering contributions to the self-energy. Scattering into IP1 final states could generate structures determined by the IP1 gap distribution and the coupled mode energies. Such structures could overlap the OP or IP0 anomalies and complicate their attribution to individual channels. Consequently, the present two-band model does not constrain channels involving IP1 or establish the strength of interlayer coupling across all five planes. A fuller treatment would require including IP1 explicitly and specifying its couplings.

\subsection{Phenomenological two-band self-energy model}

Starting from the normal anisotropic Migdal--Eliashberg equation~\cite{Margine2013AnisotropicME}, we replace the gap in its kernel by the prescribed, frequency-independent $\Delta(k')$ and write

\begin{align}
Z(k,i\omega_n)
={}&1+\frac{\pi T}{N_F\omega_n}
\sum_{k',n'}\frac{\omega_{n'}}
{\sqrt{\omega_{n'}^2+\Delta^2(k')}}\,
\delta(\xi_{k'})
\nonumber\\
&\times\lambda^{\mathrm{mic}}(k,k',n-n').
\label{eq:ME_Z_imag}
\end{align}
We use $k_B=\hbar=1$, with temperature $T$ and fermionic Matsubara frequency $\omega_n=(2n+1)\pi T$. Here $N_F$ is the density of states at the Fermi level and $\lambda^{\mathrm{mic}}$ is the microscopic normal-channel electron--phonon kernel. The electronic energy $\xi_k$ is measured relative to the Fermi level, and $\delta(\xi_k)$ restricts the contributing states to the Fermi surface.

Writing $k'=(b,\mathbf{k}')$, the Fermi-surface sum of a function $F_b(\mathbf{k}')$ is

\begin{equation}
	\frac{1}{N_F}
	\sum_b
	\sum_{\mathbf{k}'}
	\delta(\xi_{b\mathbf{k}'})
	F_b(\mathbf{k}'),
	\label{eq:FS_sum}
\end{equation}
where $b\in\{\mathrm{OP},\mathrm{IP0}\}$. A momentum near the Fermi surface is written as $\mathbf{k}'=\mathbf{k}_{F,b}(\theta_b)+q_\perp\hat{\mathbf n}_b(\theta_b)$. Here $\theta_b$ parameterizes the Fermi surface of band $b$ as a one-dimensional contour, and $\mathbf{k}_{F,b}(\theta_b)$ is the corresponding momentum on that contour. The local unit normal is $\hat{\mathbf n}_b(\theta_b)$, and $q_\perp$ is the signed displacement along it.
To leading order in the displacement from the Fermi surface, using $d^2k'=|d\mathbf{k}_{F,b}/d\theta_b|\,d\theta_b\,dq_{\perp}$ together with $\delta(\xi_{b\mathbf{k}'}) = \delta(q_{\perp})/|v_{F,b}(\theta_b)|$, the summation becomes
\begin{equation}
	\sum_b
	\eta_b
	\int d\theta_b\,
	J_b(\theta_b)F_b(\theta_b),
	\label{eq:FS_projection}
\end{equation}
where
\begin{equation}
	\begin{aligned}
		\rho_b(\theta_b)
		&=
		\frac{1}{(2\pi)^2}
		\frac{
			\left|d\mathbf{k}_{F,b}/d\theta_b\right|
		}{
			|v_{F,b}(\theta_b)|
		},
		\\[4pt]
		N_b
		&=
		\int d\theta_b\,
		\rho_b(\theta_b),
		\\[4pt]
		J_b(\theta_b)
		&=
		\frac{\rho_b(\theta_b)}{N_b},
		\qquad
		\eta_b
		=
		\frac{N_b}{N_F}.
	\end{aligned}
	\label{normalizeddistribution}
\end{equation}
Thus $J_b(\theta_b)$ describes the normalized distribution of available final states along the Fermi surface of band $b$, while $\eta_b$ represents its overall density-of-states (DOS) weight. 
In the present phenomenological implementation, $\eta_b$ is absorbed once into the effective coupling coefficient of the corresponding scattering channel, as specified below. The remaining angular weight is normalized according to $\int d\theta_b\,J_b(\theta_b)=1$.

The microscopic electron--phonon kernel is introduced through its spectral representation,
\begin{equation}
\lambda_{\nu}^{\mathrm{mic}}(k,k',n-n')
=2\int_0^\infty d\Omega\,
\frac{\Omega\,\alpha^2F^\nu(k,k',\Omega)}
{(\omega_n-\omega_{n'})^2+\Omega^2},
\label{eq:lambda_spectral}
\end{equation}
where $\lambda^{\mathrm{mic}}=\sum_\nu\lambda_\nu^{\mathrm{mic}}$ and
\begin{equation}
\alpha^2F^\nu(k,k',\Omega)
=N_F|g_{ab}^\nu(\mathbf q)|^2B_\nu(\Omega),
\label{eq:microscopic_spectral}
\end{equation}
with $\mathbf q=\mathbf k-\mathbf k'$. For an ideal Einstein spectrum, $B_\nu(\Omega)=\delta(\Omega-\Omega_\nu)$, this gives
\begin{subequations}
\label{eq:Einstein_kernel}
\begin{align}
\lambda_{\nu}^{\mathrm{mic}}(a\mathbf k,b\mathbf k',n-n')
={}&\frac{2N_F|g_{ab}^\nu(\mathbf q)|^2}{\Omega_\nu}
\nonumber\\
&\times D_\nu(n-n'),
\label{eq:Einstein_microscopic}\\
D_\nu(n-n')
={}&\frac{\Omega_\nu^2}{(\omega_n-\omega_{n'})^2+\Omega_\nu^2}.
\label{eq:Einstein_propagator}
\end{align}
The microscopic kernel does not include the final-band DOS factor $\eta_b$.

In the angularly averaged approximation, we retain the normal component
\begin{equation}
\mathcal G_{z,ab}^{\nu}
=\left\langle |g_{ab}^{\nu}|^2\right\rangle_{ab},
\label{eq:vertex_projections}
\end{equation}
where $\langle\cdots\rangle_{ab}$ denotes a representative double Fermi-surface average with normalized weights $J_aJ_b$. This removes the initial-state momentum dependence of the normal self-energy and treats the vertex as constant along the final-state contour, while retaining the angular dependence of the prescribed gap and $J_b$.

We distinguish the coefficient before absorbing the final-band DOS weight,
\begin{equation}
\bar\lambda_{z,ab}^{\nu}
=\frac{2N_F\mathcal G_{z,ab}^{\nu}}{\Omega_\nu},
\label{eq:Einstein_averaged}
\end{equation}
from the effective coefficient after the Fermi-surface projection,
\begin{equation}
\lambda_{z,ab}^{\nu}
\equiv\eta_b\bar\lambda_{z,ab}^{\nu}
=\frac{2N_b\mathcal G_{z,ab}^{\nu}}{\Omega_\nu}.
\label{eq:Einstein_effective}
\end{equation}
With the prescribed final-state gap magnitude $\Delta_b(\theta_b)$, Eq.~\eqref{eq:ME_Z_imag} becomes
\begin{align}
Z_a(i\omega_n)
={}&1+\frac{\pi T}{\omega_n}
\sum_{b,\nu,n'}\lambda_{z,ab}^{\nu}D_\nu(n-n')
\nonumber\\
&\times\int d\theta_b\,J_b(\theta_b)
\frac{\omega_{n'}}
{\sqrt{\omega_{n'}^2+\Delta_b^2(\theta_b)}}.
\label{eq:ME_Z_projected}
\end{align}
\end{subequations}
Thus the effective normal-channel coefficients listed in Table~\ref{tab:epc_parameters} include $\eta_b$ once; no additional DOS factor multiplies the normalized angular integral.

We distinguish the extrapolated amplitude $\Delta_{0,b}$ from the largest gap $\Delta_b^{\max}$ on the model contour; their angular parameterizations are given below.

Analytically continuing Eq.~\eqref{eq:ME_Z_projected} to $i\omega_n\to\omega+i0^+$ gives the low-temperature retarded normal self-energy. Define
\begin{align}
K_\nu(\omega,\omega')
={}&\frac{1}{\omega'+\omega+\Omega_\nu+i0^+}
\nonumber\\
&-\frac{1}{\omega'-\omega+\Omega_\nu-i0^+}.
\label{eq:retarded_kernels}
\end{align}
Then
\begin{align}
[1-Z_a(\omega)]\omega
={}&\sum_{b,\nu}\frac{\lambda_{z,ab}^{\nu}\Omega_\nu}{2}
\int_0^\infty d\omega'\,K_\nu(\omega,\omega')
\nonumber\\
&\times\int d\theta_b\,J_b(\theta_b)\,
\mathrm{Re}\left[
\frac{\omega'}{\sqrt{\omega'^2-\Delta_b^2(\theta_b)}}
\right].
\label{eq:real_axis_Z}
\end{align}
Here and below the real-axis functions are retarded, with $\omega=E-E_F$. The square root is positive for $\omega'>|\Delta_b|$ and continued with the retarded branch. The ungapped reference is obtained by setting the gap to zero in the normal self-energy kernel and spectral function while retaining the normal electron--phonon couplings and normalized final-state weights. The numerical model uses Lorentzian phonon broadening with a common half width at half maximum $\Gamma_{\mathrm{ph}}=2.5$ meV to smooth structures near $\Omega_\nu+\Delta_b^{\max}$; the implementation is specified under Simulation parameters below. The formulas above display the ideal-mode limit.

Defining the electronic self-energy as $\Sigma_a(\omega)=\omega\left[1-Z_a(\omega)\right]$, we obtain the imaginary part of $\Sigma_a(\omega)$ for $\omega<0$
\begin{align}
	-\mathrm{Im}\Sigma_a(\omega)
	={}&
	\sum_{b,\nu}
	\frac{\pi\lambda_{z,ab}^{\nu}\Omega_\nu}{2}
	\int d\theta_b\,J_b(\theta_b)
	\nonumber\\
	&\times
	\frac{|\omega|-\Omega_\nu}
	{\sqrt{
			(|\omega|-\Omega_\nu)^2-\Delta_b^2(\theta_b)
	}}
	\nonumber\\
	&\times
	\Theta\!\left[
	|\omega|-\Omega_\nu-|\Delta_b(\theta_b)|
	\right],
	\label{eq:ImZ_threshold}
\end{align}
The real and imaginary parts of the self-energy are related by the Kramers--Kronig relation,
\begin{equation}
	\begin{aligned}
		\mathrm{Re}\Sigma_a(\omega)
		&=
		\frac{1}{\pi}
		\mathcal{P}
		\int_{-\infty}^{\infty}
		d\omega'\,
		\frac{\mathrm{Im}\Sigma_a(\omega')}
		{\omega'-\omega}.
	\end{aligned}
	\label{eq:self_energy_parts}
\end{equation}
where $\mathcal{P}$ denotes the Cauchy principal-value integral. 

For a target band $a$, we denote by
$\Sigma_{a\leftarrow b}(\omega)$ the contribution to its band-diagonal
self-energy arising from scattering into final states on band $b$.
The notation $a\leftarrow b$ labels a band-resolved scattering channel
and does not denote a coherent off-diagonal band self-energy entering
the Green's function.

The total self-energy of each band is therefore obtained by
summing the corresponding intraband and interband scattering contributions,
\begin{equation}
	\begin{aligned}
		\Sigma_{\mathrm{OP}}(\omega)
		&=
		\Sigma_{\mathrm{OP}\leftarrow\mathrm{OP}}(\omega)
		+
		\Sigma_{\mathrm{OP}\leftarrow\mathrm{IP0}}(\omega),
		\\[4pt]
		\Sigma_{\mathrm{IP0}}(\omega)
		&=
		\Sigma_{\mathrm{IP0}\leftarrow\mathrm{IP0}}(\omega)
		+
		\Sigma_{\mathrm{IP0}\leftarrow\mathrm{OP}}(\omega).
	\end{aligned}
	\label{eq:band_resolved_selfenergy}
\end{equation}

\subsection{OP and IP0 Fermi-surface parameterization}

We next specify the Fermi-surface geometry, superconducting gap, and normalized final-state weight for the OP and IP0 bands. 
For each band $b$, the Fermi-surface line-element factor is $\ell_b(\theta_b)=|d\mathbf{k}_{F,b}/d\theta_b|$. For the numerical calculation, we parameterize the normalized final-state weight as
\begin{equation}
	J_b(\theta_b)
	=
	\frac{
		\ell_b(\theta_b)/u_{b}(\theta_b)
	}{
		\displaystyle
		\int d\theta_b'\,
		\ell_b(\theta_b')/u_{b}(\theta_b')
	},
	\label{eq:Jb_parameterization}
\end{equation}
For both bands, we use the following dimensionless weighting profile:
\begin{equation}
	u_{b}(\theta_b)
	=
	u_{\max}^{b}
	-
	\left(
	u_{\max}^{b}-u_{\min}^{b}
	\right)
	\left[
	\frac{|\Delta_b(\theta_b)|}
	{\Delta_b^{\max}}
	\right]^{\beta_b}.
	\label{eq:vF_common}
\end{equation}
The dimensionless profile in Eq.~(\ref{eq:vF_common}) is used only to parameterize the
relative final-state weight along the Fermi surface and should not be
interpreted as the measured quasiparticle velocity. We set
$u_{\max}=1$,
$(u_{\min}^{\mathrm{OP}},u_{\min}^{\mathrm{IP0}})
=(0.35,0.28)$, and
$(\beta_{\mathrm{OP}},\beta_{\mathrm{IP0}})=(4,4)$
throughout the calculation. The exponents $\beta_b$ are distinct from the hole concentrations $p_b$.

For the OP band, we use the angle $\alpha$ ($0\leq\alpha\leq\pi/4$) measured from the nodal
direction, and approximate the Fermi-surface
line element as constant. The superconducting gap is
\begin{equation}
	\Delta_{\mathrm{OP}}(\alpha)
	=
	\Delta_{\mathrm{OP}}^{\max}\sin(2\alpha),
	\
	\ell_{\mathrm{OP}}(\alpha)\simeq\mathrm{const.}
	\label{eq:OP_parameterization}
\end{equation}
For OP, $\Delta_{0,\mathrm{OP}}=\Delta_{\mathrm{OP}}^{\max}$. Only the gap magnitude enters the retained normal-channel calculation, so the angular integrals can be evaluated on $0\leq\alpha\leq\pi/4$ provided $J_{\mathrm{OP}}$ is normalized on that same interval; no additional symmetry factor is then required.

For IP0, the experimentally observed Fermi pocket is approximated by an
ellipse centered at $\mathbf{k}_c=(1/2,1/2)\pi/a$, with semimajor axis $r_{\mathrm{AF}}$ along the antiferromagnetic zone boundary and semiminor axis $r_{\mathrm{node}}$ along the nodal direction. The Fermi surface is parameterized as
\begin{equation}
	\mathbf{k}_{F,\mathrm{IP0}}(\theta)
	=
	\mathbf{k}_c
	+
	r_{\mathrm{AF}}\cos\theta\,\hat{\mathbf e}_{\mathrm{AF}}
	+
	r_{\mathrm{node}}\sin\theta\,\hat{\mathbf e}_{\mathrm{node}},
	\label{eq:IP0_FS}
\end{equation}
where
$\hat{\mathbf e}_{\mathrm{AF}}=(1,-1)/\sqrt{2}$ and
$\hat{\mathbf e}_{\mathrm{node}}=(1,1)/\sqrt{2}$.
The corresponding line-element factor is
\begin{equation}
	\ell_{\mathrm{IP0}}(\theta)
	=
	\sqrt{r_{\mathrm{AF}}^2\sin^2\theta+r_{\mathrm{node}}^2\cos^2\theta}.
	\label{eq:IP0_line}
\end{equation}
Because the IP0 pocket does not extend into the antinodal region,
its gap distribution is constrained by the experimentally accessible
momentum range. We introduce
\begin{equation}
	\Delta_{\mathrm{IP0}}(\theta)
	=
	\Delta_{0,\mathrm{IP0}}
	\sin\!\left[2\alpha_{\mathrm{eff}}(\theta)\right],
	\label{eq:IP0_parameterization}
\end{equation}
with $\alpha_{\mathrm{eff}}(\theta)=\alpha_c|\cos\theta|$ and $\Delta_{0,\mathrm{IP0}}=\Delta_{\mathrm{IP0}}^{\max}/\sin(2\alpha_c)$, on $0\leq\theta<2\pi$. This expression specifies the nonnegative gap magnitude, which vanishes at the nodes. The phase structure is not needed because the anomalous electron--phonon channel is omitted. The ellipse parameter $\theta$ and the effective angle $\alpha_{\mathrm{eff}}$ are distinct from the experimental cut angle. All contour averages use weights normalized on their stated integration domain. 

\begin{table}[t]
	\caption{
		Effective dimensionless electron--phonon coupling parameters. Unlisted channels are set to zero. Both directions of OP--IP0 scattering are included for each mode in the interband calculation.
	}
	\label{tab:epc_parameters}
	\centering
	\begin{ruledtabular}
		\begin{tabular}{ccccc}
			Channel $a\leftarrow b$
			&
			$\Omega_\nu$ (meV)
			&
			\shortstack{Norm.\\$\lambda_{z,ab}^{\nu}$}
			&
			\shortstack{SC\\$\lambda_{z,ab}^{\nu}$}
			&
			\shortstack{Inter.\\$\lambda_{z,ab}^{\nu}$}
			\\
			\hline
			OP $\leftarrow$ OP   & 40 & 0.42 & 0.42 & 0.42 \\
			OP $\leftarrow$ OP   & 70 & 0.13 & 0.13 & 0.13 \\
			IP0 $\leftarrow$ IP0 & 70 & 0.22 & 0.22 & 0.22 \\
			OP $\leftarrow$ IP0  & 40 & 0    & 0    & 0.10 \\
			OP $\leftarrow$ IP0  & 70 & 0    & 0    & 0.10 \\
			IP0 $\leftarrow$ OP  & 40 & 0    & 0    & 0.25 \\
			IP0 $\leftarrow$ OP  & 70 & 0    & 0    & 0.10 \\
		\end{tabular}
	\end{ruledtabular}
\end{table}

The 40-meV mode is assigned phenomenologically to apical-oxygen vibrations associated with the outer CuO$_2$ planes. The absence of local apical oxygen on IP0 does not by itself rule out OP--IP0 scattering mediated by phonon modes involving apical-oxygen motion. The strength of such scattering depends on the relevant electron--phonon matrix elements. In the interband calculation, both directions are therefore retained: the effective 40-meV couplings are 0.10 for OP $\leftarrow$ IP0 and 0.25 for IP0 $\leftarrow$ OP, while both 70-meV interband couplings are 0.10. The interband channels are omitted from the ungapped reference and the intraband-only superconducting calculation. The coefficients in Table~\ref{tab:epc_parameters} are independently chosen phenomenological self-energy parameters, rather than values derived from a common microscopic vertex; their ratios are not used to infer a band DOS ratio.

\begin{table}[t]
	\caption{Experimentally constrained model parameters. The 30-meV OP gap maximum is a model input constrained by the $d$-wave extrapolation; the final-state average includes OP regions not directly sampled in the present measurements. Here $\Delta_b^{\max}$ is the largest gap on the model contour and $\Delta_{0,b}$ is the extrapolated amplitude.}
	\label{tab:global_parameters}
	\centering
	\begin{ruledtabular}
		\begin{tabular}{lc}
			Parameter & Value \\
			\hline
			
			$(\Delta_{\mathrm{OP}}^{\max},
			\Delta_{\mathrm{IP0}}^{\max})$
			& $(30,35)$ meV \\
			
			$(\Delta_{0,\mathrm{OP}},
			\Delta_{0,\mathrm{IP0}})$
			& $(30,72)$ meV \\
			
			$\alpha_c$
			& $14.5^\circ$ \\
			
			$(r_{\mathrm{AF}},r_{\mathrm{node}})$
			& $(0.21,0.073)\,\pi/a$ \\
			
			$(k_{F,\mathrm{OP}},k_{F,\mathrm{IP0}})$
			& $(0.2,0.1)\,\pi/a$ \\
			
			$(v_{\mathrm{OP}}^{0},
			v_{\mathrm{IP0}}^{0})$
			& $(2.2,2.8)$ eV$/(\pi/a)$ \\
		\end{tabular}
	\end{ruledtabular}
\end{table}

\subsection{Calculation of spectral functions and quasiparticle dispersions}

For each cut, the local gap is fixed at $\Delta_{a,\mathrm{local}}=\Delta_a(\theta_a^{\mathrm{cut}})$, using the model gap parameterization given above. It is zero on a nodal cut and finite on an off-nodal cut. Here $\theta_a^{\mathrm{cut}}$ denotes the corresponding coordinate on the model Fermi-surface contour. The off-nodal label $\theta=14.5^\circ$ in Fig.~\hyperref[Fig4]{\ref{Fig4}(d)} uses the experimental angular convention of Fig.~\ref{Fig1}; it is distinct from the ellipse parameter in Eq.~\eqref{eq:IP0_FS}. For this cut, the prescribed local gap inputs are $\Delta_{\mathrm{OP},\mathrm{local}}=30\sin(2\times14.5^\circ)\simeq14.5$ meV and $\Delta_{\mathrm{IP0},\mathrm{local}}=35$ meV.

In the fixed-gap BCS construction used for Fig.~\ref{Fig4}, the normal self-energy dresses the electron propagator while the imposed pairing term is retained:
\begin{equation}
\begin{aligned}
G_{11,a}(k,\omega)
&=\frac{z_a(\omega)+\epsilon_{a,k}}
{z_a^2(\omega)-\epsilon_{a,k}^2-\Delta_{a,\mathrm{local}}^2},\\
z_a(\omega)
&=\omega+i\Gamma_a-\Sigma_a(\omega).
\end{aligned}
\label{eq:green_function}
\end{equation}
The spectral function is
\begin{equation}
A_a(k,\omega)=-\frac{1}{\pi}\mathrm{Im}\,G_{11,a}(k,\omega).
\label{eq:spectral_function}
\end{equation}
Here $\epsilon_{a,k}$ is the bare dispersion. Setting $\lambda_{\phi,ab}^{\nu}=0$ removes only the phonon-induced anomalous correction; the prescribed BCS gap is retained. The normal self-energy changes the dispersion, linewidth, and spectral-peak positions, but the resulting spectra are not used to update the input gap. Phenomenological broadenings $\Gamma_{\mathrm{OP}}=20$ meV and $\Gamma_{\mathrm{IP0}}=5$ meV are added in the spectral-function calculation.
The maps in Fig.~\ref{Fig4}(c,d) show the equal-weight sum $A_{\mathrm{OP}}(k,\omega)+A_{\mathrm{IP0}}(k,\omega)$, convolved with the Gaussian energy and momentum resolutions specified below.

Neglecting damping when locating a quasiparticle pole gives
\begin{equation}
[\omega-\mathrm{Re}\Sigma_a(\omega)]^2
=\epsilon_{a,k}^2+\Delta_{a,\mathrm{local}}^2,
\label{eq:pole_condition}
\end{equation}
consistent with Eq.~\eqref{eq:green_function}.

A linear bare dispersion, $\epsilon_{a,k}=-v_a^0(k-k_{F,a})$, is used. Here $k$ is a one-dimensional coordinate along a cut, with the same origin and orientation as its $k_{F,a}$; it is distinct from the two-dimensional pocket coordinate in Eq.~\eqref{eq:IP0_FS}.

\subsection{Simulation parameters}
The phonon-induced structures are broadened using the Lorentzian function $L_{\Gamma_{\mathrm{ph}}}(x)=\Gamma_{\mathrm{ph}}/[\pi(x^2+\Gamma_{\mathrm{ph}}^2)]$, where $x$ is an energy offset. The common half width at half maximum (HWHM) is $\Gamma_{\mathrm{ph}}=2.5$ meV, corresponding to a full width at half maximum of 5 meV. In the numerical evaluation of Eq.~\eqref{eq:retarded_kernels}, this is implemented by replacing $\pm i0^+$ with $\pm i\Gamma_{\mathrm{ph}}$ in the two denominators. The real and imaginary parts are obtained from the same broadened causal kernel. 
The simulated spectra are further convolved with Gaussian energy and momentum resolutions characterized by standard deviations $\sigma_E = 1$ meV and $\sigma_k = 0.002\pi/a$, respectively. 
The phonon center energies and effective normal-channel couplings are summarized in Table~\ref{tab:epc_parameters}. 
Experimentally constrained model parameters are summarized in Table~\ref{tab:global_parameters}. The gap maxima are $\Delta_{\mathrm{OP}}^{\max}=30$ meV and $\Delta_{\mathrm{IP0}}^{\max}=35$ meV, with corresponding extrapolated amplitudes $\Delta_{0,\mathrm{OP}}=30$ meV and $\Delta_{0,\mathrm{IP0}}\simeq72$ meV.

\linespread{0.97}\selectfont

\end{document}